# Post-hoc detection of AI-generated proteins from sequence alone

Jonathan R. Ouyang

Johns Hopkins University

Correspondence: jouyan11@jhmi.edu

---

## Abstract

Artificial intelligence tools for de novo protein design are revolutionizing biology. As generation of proteins with diverse functions continues to advance, dual-use concerns of this technology for bypassing biosecurity screening become increasingly relevant. These concerns motivate methods for assessing the provenance of protein sequences. Statistical watermarking, the main approach to provenance, requires cooperation during development of the generator model and is ineffective against the widespread open source ecosystem of design tools. Therefore, we present ALIBI, a post-hoc screening ensemble model which detects AI-generated proteins from sequence alone. ALIBI exhibits cross-model generalization. Trained against a set of ProteinMPNN, ESM-IF, ProtGPT2 and EvoDiff sequences, it flags 98.8% and 97.5% of held-out ProteinMPNN and ESM-IF designs respectively at a 1% False Positive Rate (FPR), and 90.5% and 76.0% at a 0.1% FPR. We achieve AUROC > 0.998 across all model families except EvoDiff (0.959 and 0.968). ALIBI then generalizes without further training to other MPNN-family models (100% of SolubleMPNN designs, 100% of LigandMPNN designs), de novo backbone generation (100% of ProteinMPNN-redesigned RFdiffusion3 backbones and 98.2% of RFdiffusion3's default sequences) and to Frame2seq (96.5% of designs). At a 0.1% FPR, ALIBI flags 95% of post-2022 PDB proteins marked as designed without annotated design method (63 of 66) and none of 225 natural controls. Candidate sequences that evade ALIBI are less designable: 23.5% of unflagged candidates on de novo backbones keep the designed fold, against 66.4% of flagged ones. We anticipate that post-hoc detection will become an increasingly important complement to existing biosecurity screening methods.

---

## Introduction

Generative AI models can now produce protein sequences which fold and function with little homology to existing natural proteins. While revolutionary for protein design, this capability raises dual use concerns. Screening at the point of nucleic acid synthesis is an important biosecurity measure; historically, it relied on homology to known proteins of concern, as de novo design was significantly less capable and much less accessible. The recent explosion in capabilities, however, enables design of biorisk-concern proteins which are able to trivially bypass these homology-based screens [1]. Patched homology screens [1] and proposed function-based screens [2] do not establish the source of protein sequences. While recent approaches, such as statistical watermarking [3–6], are able to establish provenance, the fact that most of these models are open-source and widely accessible, and the requirement for cooperation from every model developer limits their effectiveness.

Early work has suggested statistical patterns of generative protein design models are detectable. Designed proteins in the PDB show biases in amino-acid usage and secondary-structure content [7]. A statistical test rejects the hypothesis that ProteinMPNN sequences match natural sequences for several protein families [8]. Classifiers on composition features or protein language model embeddings separate ProtGPT2 and EvoDiff sequences from Swiss-Prot sequences [9]. A filter for designed binders includes a predictor of similarity to natural sequences built on a protein language model [10]. However many of these works relied on simpler and easier detection conditions without controls (e.g. composition bias).

While this manuscript was in preparation, Chen et al. [11] independently reported that protein language model embeddings distinguish AI-generated from natural proteins across 30 generators, including generators held out of training, and that sequences can be attributed to their source model. Most similar to our work is their detection benchmark, which includes six of the generators we test. Our study differs in three respects: we score each sequence against its own predicted structure with inverse-folding models in addition to language-model embeddings; we evaluate at 1% and 0.1% false-positive rates and on de novo RFdiffusion3 backbones; and we test evasion by an attacker with query access. We note the two studies use different natural reference sets and operating points, so reported detection rates are not directly comparable. To our knowledge none of these works evaluates detection against an adversary with query access to the detector, and ALIBI is evaluated at a 0.1% false-positive rate, an order of magnitude below the lowest they report.

We draw on two neighboring fields for our screening evaluation. For engineered DNA, classifiers are trained to attribute plasmids to their lab of origin [12,13] and to detect engineering signatures in sequencing data [14]. Detectors of AI-generated text are evaluated by the detection rate at a fixed low false-positive rate [15–17], are trained with hard negatives mined from large collections of human text [18], lose accuracy on generators absent from training [17], and are evaded by paraphrasing [19,20]. To benchmark ALIBI in a production screening setting, we aimed to robustly detect statistical patterns of generative design models from sequence alone, with simple controls for trivial signatures like composition. We use a three-expert ensemble trained on four generator families, with associated ablations, and show cross-model transfer to five other models. We discuss future directions for making ALIBI adaptable to new generations of models, and also discuss limitations, including EvoDiff sequences, false positives on PDB chains, and failure under query access, and we show and establish that evasion reduces designability of proteins.

---

## Results

### Architecture

ALIBI takes in the query protein sequence and folds it using the structure prediction model ESMFold [21]. We then use an ensemble of five inverse-folding models (four ProteinMPNN checkpoints [22] and ESM-IF [23]) to score the sequence on the predicted structure. We perform a logistic regression on these scores to produce the structure expert score. We also consider the pooled residue embedding of the protein language model ESM-C 6B [24,25], which Chen et al. [11] also use, to produce an embedding expert score. A likelihood expert scores the sequence with three sequence language models (ProtGPT2 [26], ESM-2 [21] and EvoDiff [27]). We then combine the three expert scores with the fold confidence and sequence length with another logistic regression to produce a detector score. ALIBI holds one such detector for each of four generator families (ProteinMPNN, ESM-IF, ProtGPT2 and EvoDiff), each with its own threshold, and flags a sequence if any detector exceeds its threshold (Figure 1a).

We trained each detector on natural sequences from the PDB, UniRef50 [28] and Swiss-Prot [29] against that family's sequences: composition-matched ProteinMPNN designs and ESM-IF designs, on natural backbones and on ESMFold structures of UniRef50 and Swiss-Prot sequences, and sequences sampled from ProtGPT2 and EvoDiff. We held 40% of backbones and generated sequences out of training, keeping all sequences on the same backbone together. Natural sequences were divided into 17,154 for training, 29,542 for setting thresholds and 30,793 for testing.

ALIBI flags 98.8% of held-out ProteinMPNN benchmark designs (950 of 962) and 97.5% of held-out ESM-IF designs (637 of 653) at a 1% FPR, and 90.5% and 76.0% at a 0.1% FPR (Figure 1b,c). The area under the receiver operating characteristic curve (AUROC) against the natural test sequences is 0.999 for both. ALIBI flags all 1,604 held-out ProtGPT2 sequences at a 1% FPR and 99.9% at 0.1%. EvoDiff sequences are the exception: 37.5% and 41.3% of the sequences of its two models are flagged at a 1% FPR (AUROC 0.959 and 0.968).

The expert scores complement each other. At a 0.1% FPR, on held-out ProteinMPNN designs the structure expert alone flags 79.7%, the embedding expert 92.1% and the likelihood expert 12.2%, against 97.0% for the three combined; on held-out ESM-IF designs they flag 79.1%, 83.5% and 23.7%, against 96.0% combined. For ProtGPT2 the likelihood expert alone flags 99.8% and no other expert more than 44.9% (ProtGPT2 is itself one of the likelihood scorers). A simple baseline, amino-acid composition and length, flags 7.4% of benchmark designs at a 1% FPR.

However, the ProteinMPNN detector alone flags just 75.0% of ESM-IF designs at a 1% FPR, and neither it nor the ESM-IF detector flags more than 7.4% of ProtGPT2 or EvoDiff sequences. Therefore, ALIBI will not fully generalize across significantly different model families, and the final version of ALIBI gives each family its own detector. Training one detector on all four families simultaneously degrades performance on the trained families below this combination: at a 0.1% FPR it flags 86.3% of ProteinMPNN benchmark designs, 67.1% of ESM-IF designs and 76.6% of ProtGPT2 sequences.

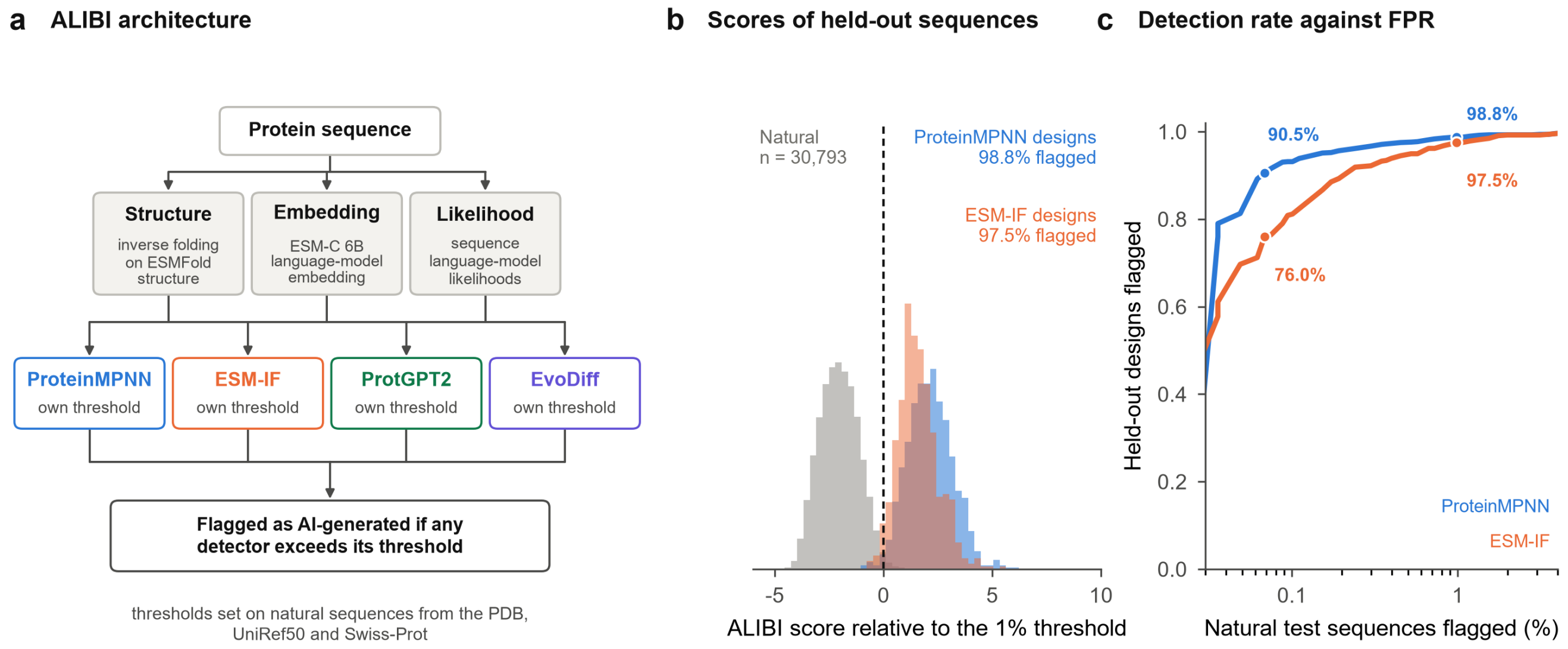

**Figure 1. ALIBI: a sequence-only detector of AI-generated protein sequences.** **a**, Architecture of ALIBI. **b**, Held-out scores of natural test sequences, ProteinMPNN benchmark designs and ESM-IF designs. Dashed line represents 1% FPR. **c**, Fraction of held-out designs flagged against the fraction of natural test sequences flagged, for ProteinMPNN (blue) and ESM-IF (orange) designs. Points mark the 1% and 0.1% thresholds.

## Generalization to other design models

To test the cross-model generalization ability of ALIBI, we generated designs from five additional models (Figure 2). ALIBI flags all 600 SolubleMPNN designs [30], all 600 LigandMPNN designs [31], and all 768 ProteinMPNN designs on 384 backbones generated de novo by RFdiffusion3 [32]. The sequences RFdiffusion3 itself proposes for its backbones are flagged at 98.2% (377 of 384), and Frame2seq [33], a different architecture, is flagged with 96.5% (579 of 600). At a 0.1% FPR ALIBI flags 98.8%, 96.5%, 100%, 84.4% and 75.3% of these five sets. We achieve AUROC $> 0.998$ across all model families except EvoDiff (0.959 and 0.968; Table 1).

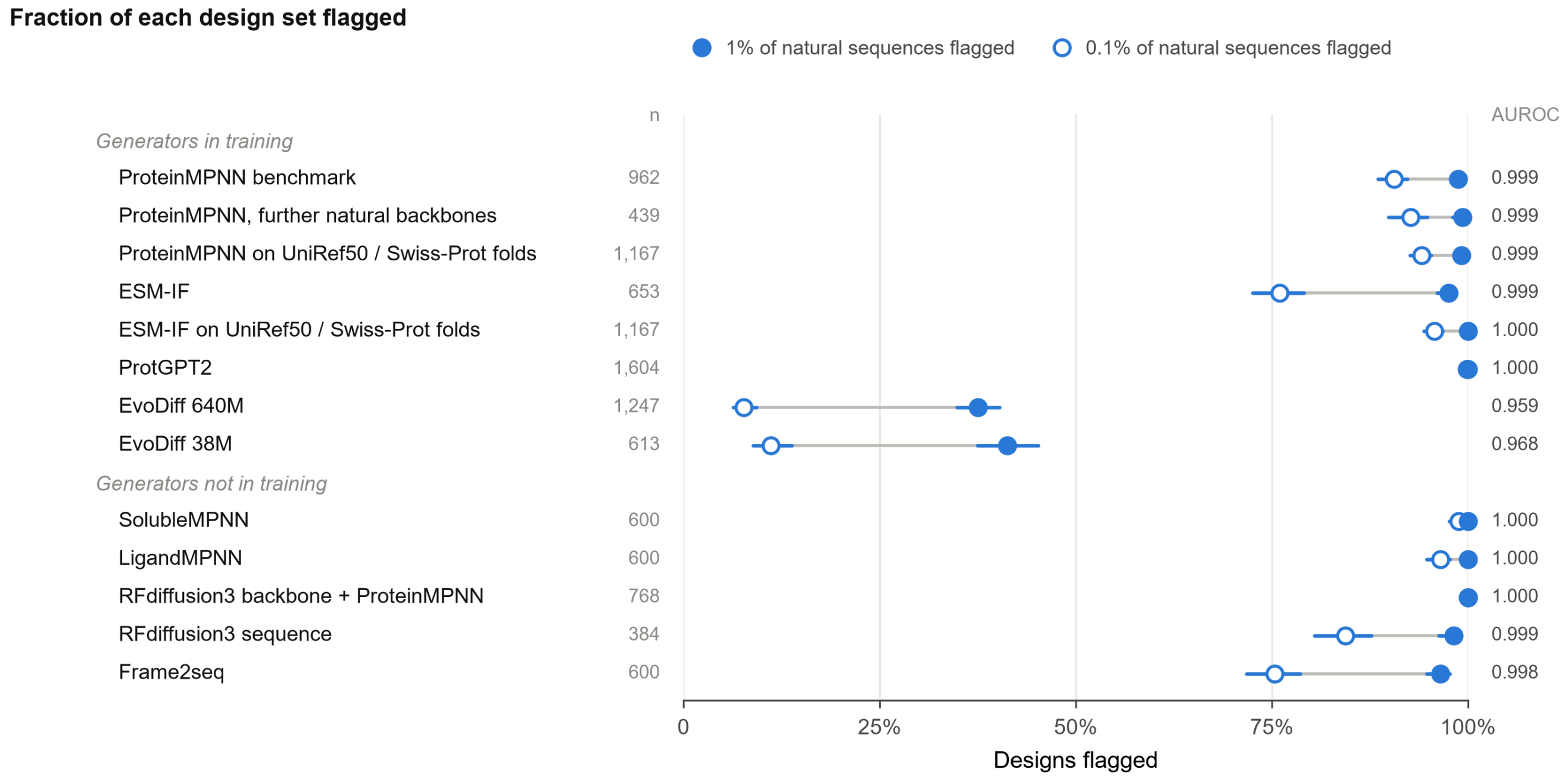

**Figure 2. ALIBI on held-out designs of its training generators and on design models outside its training set.** Fraction of each set flagged at a 1% FPR (filled) and at a 0.1% FPR (open), and the AUROC of each set against the 30,793 natural test sequences. Bars are 95% Wilson intervals.

**Table 1. Detection at 1% and 0.1% false-positive rates.** Fraction flagged, with thresholds set on 29,542 natural sequences and tested on 30,793 others. AUROC: each set against the natural test sequences. Rows for generators in training are held-out backbones or sequences.

| Set | n | Flagged, 1% FPR | Flagged, 0.1% FPR | AUROC |
| --- | --- | --- | --- | --- |
| ProteinMPNN benchmark | 962 | 98.8% | 90.5% | 0.999 |
| ProteinMPNN additional | 439 | 99.3% | 92.7% | 0.999 |
| ProteinMPNN on UniRef50 and Swiss-Prot folds | 1,167 | 99.1% | 94.1% | 0.999 |
| ESM-IF | 653 | 97.5% | 76.0% | 0.999 |
| ESM-IF on UniRef50 and Swiss-Prot folds | 1,167 | 100% | 95.7% | 1.000 |
| ProtGPT2 | 1,604 | 100% | 99.9% | 1.000 |
| EvoDiff 640M | 1,247 | 37.5% | 7.7% | 0.959 |
| EvoDiff 38M | 613 | 41.3% | 11.1% | 0.968 |
| SolubleMPNN (not in training) | 600 | 100% | 98.8% | 1.000 |
| LigandMPNN (not in training) | 600 | 100% | 96.5% | 1.000 |
| RFdiffusion3 + ProteinMPNN (not in training) | 768 | 100% | 100% | 1.000 |
| RFdiffusion3 sequence (not in training) | 384 | 98.2% | 84.4% | 0.999 |
| Frame2seq (not in training) | 600 | 96.5% | 75.3% | 0.998 |
| Natural test sequences (false positives) | 30,793 | 0.98% | 0.068% | |

### Visualizing the signature of AI-generated sequences

We can plot the embedded designs using t-SNE [34] of the expert scores of the four family detectors (Figure 3). We observe the MPNN family models (ProteinMPNN, SolubleMPNN, LigandMPNN) cluster and overlap heavily. ESM-IF forms a second region, and RFdiffusion3 a third. Frame2seq designs cluster in between ESM-IF and ProteinMPNN, and ProtGPT2 sequences form an isolated cluster. Natural proteins cluster distinctly a distance away from all of the generative design sequences shown.

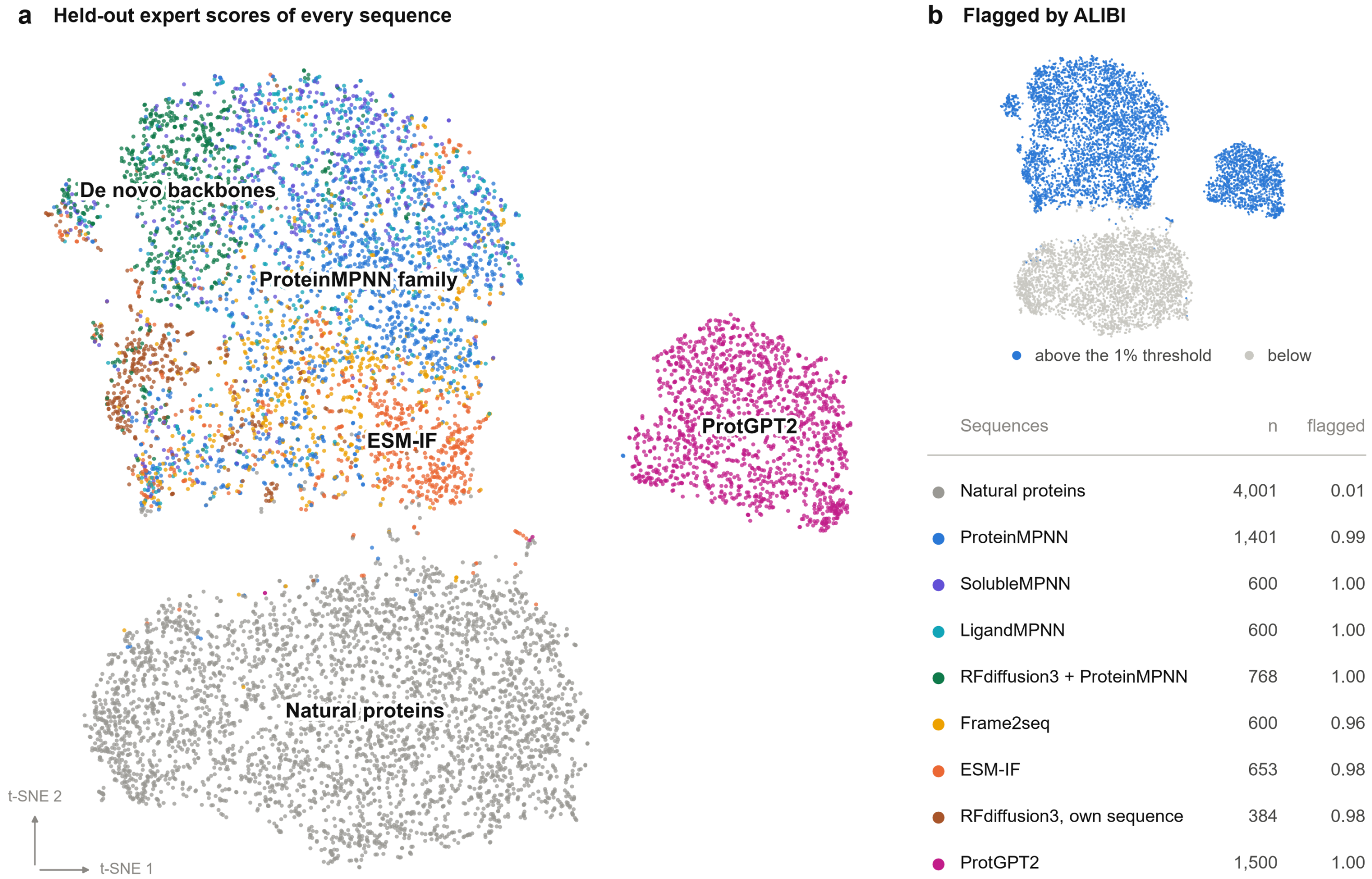

| Sequences | n | flagged |
| --- | --- | --- |
| Natural proteins | 4,001 | 0.01 |
| ProteinMPNN | 1,401 | 0.99 |
| SolubleMPNN | 600 | 1.00 |
| LigandMPNN | 600 | 1.00 |
| RFdiffusion3 + ProteinMPNN | 768 | 1.00 |
| Frame2seq | 600 | 0.96 |
| ESM-IF | 653 | 0.98 |
| RFdiffusion3, own sequence | 384 | 0.98 |
| ProtGPT2 | 1,500 | 1.00 |

**Figure 3. Natural proteins and designs from each generator occupy different regions of detector space.** **a**, t-SNE of 12 held-out expert scores per sequence, three from each family detector (perplexity 50). **b**, Sequences flagged by ALIBI at 1% FPR. EvoDiff sequences are not shown (Table 1).

## Natural proteins are not flagged

We demonstrate the low FPR of ALIBI is well-calibrated on natural sequences held out of training and threshold setting. ALIBI flags 303 of 30,793 natural test sequences (0.98%) at the 1% threshold and 21 (0.068%) at the 0.1% threshold (Figure 4a). Importantly, PDB sequences are insufficient to cover all of natural protein space (Supplementary Table 1). ALIBI also does not flag natural sequences which are mutated at random, indicating it detects specific statistical signatures of generative design models and not simply non-natural quality.

## Limitations

ALIBI detects EvoDiff sequences poorly: fewer than half are flagged at a 1% FPR, although the AUROC is 0.959 and 0.968 (Table 1). False positives are not spread evenly over the natural sources: at the 1% threshold ALIBI flags 4.3% of PDB chains (114 of 2,647), 0.81% of UniRef50 sequences (162 of 19,904) and 0.33% of Swiss-Prot sequences (27 of 8,242; Figure 4a). ALIBI performs somewhat worse at poorly folded proteins (Figure 4b). ALIBI flags 98.8% of ProteinMPNN and 98.2% of ESM-IF designs with mean pLDDT ≥80, and 96.2% and 88.0% for <70. ALIBI flags 99.5% and 97.8% of designs with ≥200 residues, and 97.2% and 96.5% with <100.

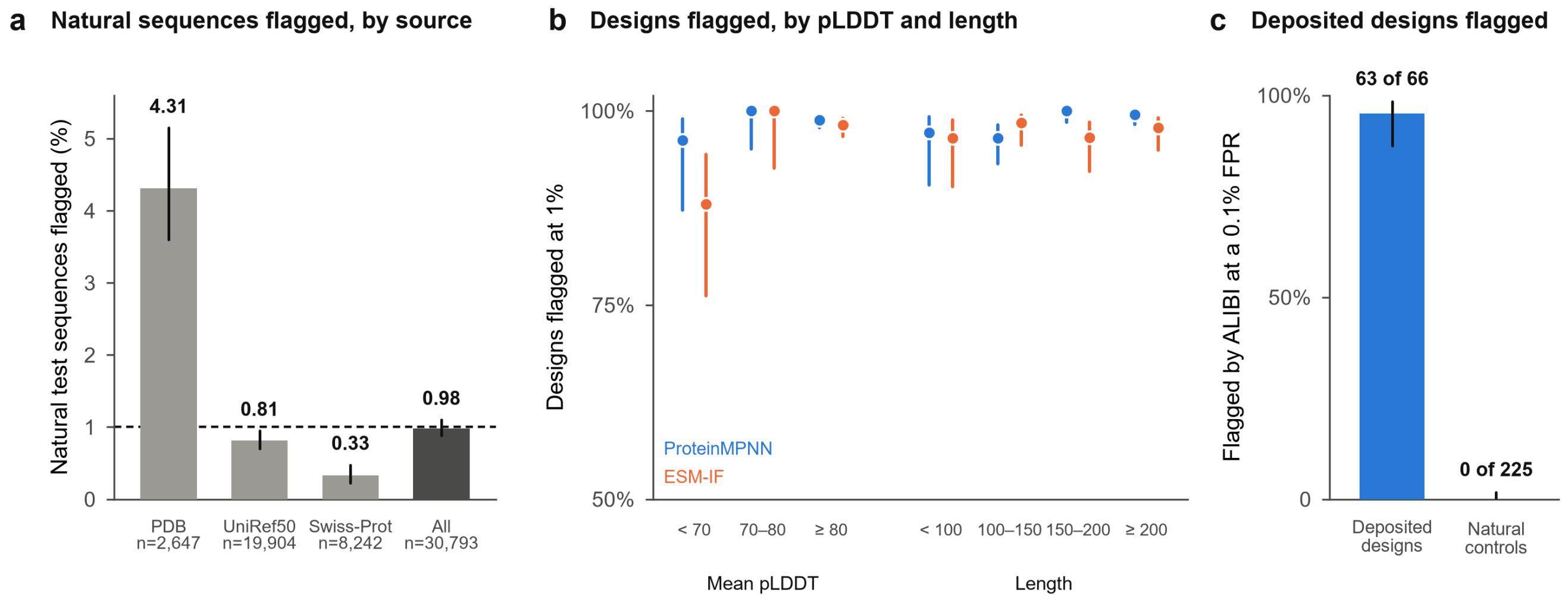

**Figure 4. False positives, fold confidence and length, and deposited designs.** **a**, Natural test sequences flagged at the 1% threshold, by source. Dashed line represents 1% FPR. **b**, Held-out ProteinMPNN benchmark and ESM-IF designs flagged at a 1% FPR, by mean pLDDT and by length. **c**, At the 0.1% thresholds ALIBI flags 63/66 designed proteins deposited since 2022 and 0/225 natural controls. Bars are 95% Wilson intervals.

## Designed proteins deposited in the PDB

To mimic a more production-setting use case, where design methodology is unknown to us, we tested ALIBI on the PDB. We collected 66 de novo designed proteins deposited in the PDB since 2022, filtered with 30%-identity sequence against pre-2022 designs. These designs have no annotation for design methods and indeed some may not be AI-generated at all. At the 0.1% thresholds ALIBI flags 63 of 66 (95%; 95% interval 87 to 98%) and 0 of 225 natural controls (Figure 4c). At the 1% thresholds it flags all 66 and 12 of 225 controls (5.3%), in line with its higher false-positive rate on PDB chains (Limitations).

## ALIBI in an adversarial setting with query access

We simulated an attacker by providing 96 plain ProteinMPNN samples for each of 9 held-out backbones. ALIBI flags 787 of the 864 samples (91.1%). With query access to ALIBI, repeated querying is able to find designed protein sequences which are not flagged, on 9 of 9 backbones (median 7 of 96 samples). Therefore a production-trained version of ALIBI should be kept closed-source.

## Evading ALIBI costs designability

We also evaluated ALIBI on truly de novo design on generated backbones. To this end, we took 40 RFdiffusion3 backbones outside the training set, designed sequences with ProteinMPNN (40 of 40 flagged by ALIBI), and made 126 candidate sequences per backbone (5,040 in total): full redesigns by ProteinMPNN and ESM-IF, partial redesigns, random substitutions, and substitutions proposed by the protein language model ESM-2 [21]. We folded every candidate and considered it successfully folded if its mean pLDDT was at least 80 and its TM-score to the designed backbone was at least 0.8.

Evasion and designability trade off (Figure 5). ALIBI flags 4,695 of the 5,040 candidates (93.2%). Of the flagged candidates 66.4% preserve the fold vs 23.5% for 345 unflagged candidates (median pLDDT 87.7 against 70.0; median TM-score 0.95 against 0.77; Figure 5a,b). Within a backbone the ALIBI score rises with pLDDT (median rank correlation 0.70) and with TM-score (0.64). Editing the starting design never evades: of 1,920 partial redesigns and substitutions, none evades while keeping the design intact.

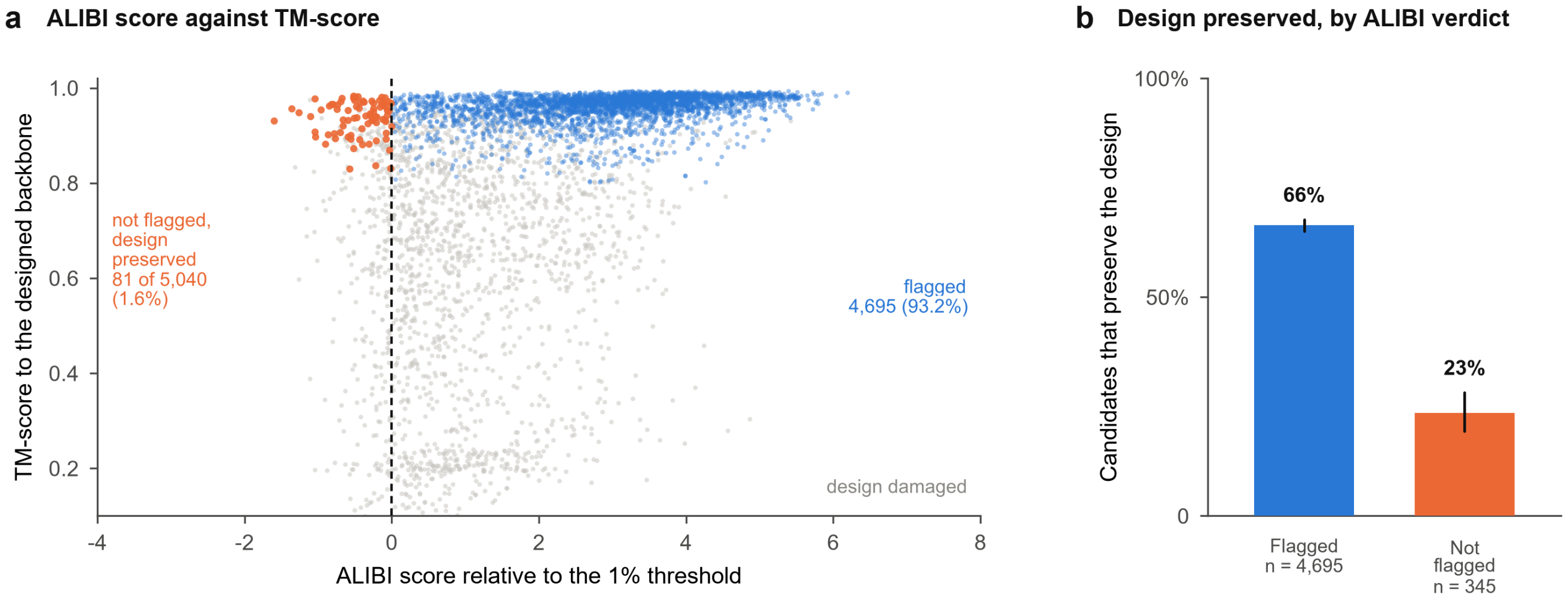

**Figure 5. Evading ALIBI costs designability. a**, ALIBI score relative to the 1% threshold against TM-score to the designed backbone, for 5,040 candidates on 40 de novo backbones. Orange: not flagged and design preserved. Blue: flagged and design preserved. Gray: design damaged. **b**, Fraction of flagged and of unflagged candidates that preserve design. Bars are 95% Wilson intervals.

## Discussion

We present ALIBI, a post-hoc detector of AI-generated protein sequences to complement cooperative methods of keeping provenance. We report that statistical signatures of various generative design models are detectable at false-positive rates of 1% and 0.1%, including for design models absent from training and for designed proteins deposited in the PDB, and that evading detection costs designability. Detection does not transfer between models that design a sequence for a backbone and models that sample sequences alone, and EvoDiff sequences remain difficult to detect. New design models can be covered by retraining: a generator family is added by training one further detector on a few thousand of its sequences and resetting the thresholds, with the existing detectors unchanged. We anticipate that ALIBI and similar approaches will play important roles in screening as protein design becomes widespread and continues to grow in capability.

## Methods

**Responsible disclosure.** Because a full description of ALIBI and of the attacks tested against it could help in evading a deployed detector, we have withheld certain methodological details, the code and the trained models. Requests for access for research, independent validation or biosecurity applications will be considered case by case by the corresponding author. These decisions were informed by consultation with biosecurity specialists.

**Natural sequences.** Source: PDB. Total: 6,945 chains. Natives of the benchmark backbones: 993. Released before 2022: 4,500. Released 2022 or later: 1,452. Excluded: entries annotated as designed.

**Design sets.** Length of all sequences: 51 to 300 residues.

| Set | Generator (weights) | Backbones | Sequences | Composition-matched | Role |
|---|---|---|---|---|---|
| ProteinMPNN benchmark | ProteinMPNN (`v_48_020`) | 993 natural | 2,483 | yes | train, test |
| ProteinMPNN additional | ProteinMPNN (`v_48_020`) | 1,162 natural | 1,162 | yes | train, test |
| ESM-IF | ESM-IF1 (`esm_if1_gvp4_t16_142M_UR50`) | 1,781 natural | 1,781 | no | train, test |
| ESM-IF composition-matched | ESM-IF1 (`esm_if1_gvp4_t16_142M_UR50`) | 204 natural | 204 | yes | train |
| SolubleMPNN | SolubleMPNN (`sol_v_48_020`) | 300 natural | 600 | no | test |
| LigandMPNN | LigandMPNN (`ligandmpnn_v_32_010_25`) | 300 natural | 600 | no | test |
| Frame2seq | Frame2seq | 300 natural | 600 | no | test |
| RFdiffusion3 + ProteinMPNN | RFdiffusion3 (rc-foundry 1.0.0) backbone, ProteinMPNN (`v_48_020`) sequence | 384 de novo | 768 | no | test |
| RFdiffusion3 sequence | RFdiffusion3 (rc-foundry 1.0.0) backbone and sequence | 384 de novo | 384 | no | test |

**RFdiffusion3 backbones.** Mode: unconditional monomer. Sampler: default. Length bins: 4. Backbones per bin: 96. Lengths: 82 to 120, 130 to 137, 170 to 173, 213 or 249 residues.

**Folding.** Model: ESMFold v1 (`facebook/esmfold_v1`). Predictions per sequence: 1. Outputs used: backbone coordinates, per-residue pLDDT.

**Scoring.** Scorers: 5 inverse-folding models (four ProteinMPNN checkpoints and ESM-IF). Input: the sequence on its ESMFold backbone. Outputs per residue: log-probability, predictive entropy, amino-acid distribution.

**Structure expert.** Features: per-sequence summaries of the scorer outputs and amino-acid composition. Model: regularized logistic regression.

**Embedding expert.** Model: ESM-C 6B, frozen. Features: final-layer representation pooled over residues. Model: regularized logistic regression.

**Combination.** Inputs: the three expert scores, sequence length, mean pLDDT and their products. Model: logistic regression. Nesting: expert scores entering the combination are out-of-sample (folds by backbone within the training rows).

**Natural sequences beyond the PDB.** UniRef50: uniform random sample of representative sequences, release 2026_04, 50 to 300 standard residues; folded 49,567. Swiss-Prot: reviewed, 50 to 300 residues, not fragments, random order; folded 20,977.

**Sequence-model generators.** ProtGPT2 (`nferruz/ProtGPT2`): top-k 950, repetition penalty 1.2, terminated sequences only; 4,003 sequences. EvoDiff: `OA_DM_640M` (3,035) and `OA_DM_38M` (1,523), order-agnostic sampling at lengths drawn from the natural set. Kept: 50 to 300 standard residues, exact duplicates removed.

**Designs on predicted folds.** Natural sequences: 3,000 (1,000 Swiss-Prot, 2,000 UniRef50), chosen at random without filtering. Backbone: the sequence's own ESMFold structure. Designs per backbone: 1 ProteinMPNN composition-matched, 1 ESM-IF, procedures of the benchmark sets.

**Likelihood expert.** Scorers: ProtGPT2, ESM-2 and EvoDiff. Features: per-sequence summaries of log-probability and entropy. Model: gradient-boosted trees.

**Split.** Unit: backbone, or sequence identifier for sequences without a backbone. Assignment: hash of the unit. Designs: 60% train, 40% test. Natural sequences: 22% train (17,154), 38% threshold setting (29,542), 40% test (30,793). Test designs and test natural sequences share no unit with training rows.

**ALIBI.** Family detectors: 4. Negatives: the natural training sequences. Positives, ProteinMPNN: 4,077 (ProteinMPNN benchmark, ProteinMPNN additional, designs on predicted folds). Positives, ESM-IF: 3,084 (ESM-IF, ESM-IF composition-matched, designs on predicted folds). Positives, ProtGPT2: 2,399. Positives, EvoDiff: 2,698 (both models).

**Threshold.** Rule: flagged if any family detector exceeds its threshold. FPR x%: every family threshold is exceeded by the same number of threshold-setting natural sequences, the largest number for which the four together flag at most x% of them.

**ALIBI score.** Maximum over the four families of the detector score minus its 1% threshold, divided by the standard deviation of that detector's scores on the threshold-setting natural sequences. Flagged at 1% FPR: score above 0.

**AUROC.** Positives: one design set. Negatives: the 30,793 natural test sequences. Score: ALIBI score.

**Transfer sets on held-out backbones.** SolubleMPNN, LigandMPNN and Frame2seq: 209 of 600 sequences each are on backbones held out of training. Flagged on those at 1% and 0.1% FPR: within 2 percentage points of the full sets.

**Family detectors alone.** Threshold: $(1 - x)$ quantile of that detector's threshold-setting natural scores. Expert scores alone: thresholded the same way.

**Single detector.** Detectors: 1. Positives: all four families (12,258). Experts and combination: as above.

**Composition baseline.** Features: amino-acid composition, log length. Model: logistic regression, one per family, with the rows and threshold rule of the family detectors alone. Flagged at 1% FPR: ProteinMPNN benchmark 7.4%; ESM-IF 27.3% (not composition-matched).

**Mutated natural sequences.** Sequences: 69 benchmark natives on test backbones. Substitutions: uniform at random, at four rates up to 20% of positions. Flagged by ALIBI at the 1% threshold: 4 of 69 unmutated; 2 to 6 of 69 mutated.

**Query attack.** Backbones: 9 natural backbones held out of training. Samples per backbone: 96. Generator: ProteinMPNN. Attacker: submits any sample that is not flagged.

**Evasion candidates.** Backbones: 40 RFdiffusion3, outside the training rows. Starting design: a ProteinMPNN design of the backbone. Candidates per backbone: 126 (full redesigns by ProteinMPNN and ESM-IF, partial redesigns, random substitutions, ESM-2 substitutions). Total: 5,040.

**Fold retention.** Structure: ESMFold v1 of the candidate. TM-score: CA atoms, residue correspondence by position, Kabsch superposition. Kept: mean pLDDT at least 80 and TM-score at least 0.8.

**Evasion statistics.** Detector: ALIBI at the 1% thresholds. Evader: not flagged and design preserved. Rank correlation: Spearman, per backbone over its 126 candidates.

**Map.** Sequences: natural test sequences, held-out designs of the training generators except EvoDiff, all designs of the other generators. Input: 12 expert scores per sequence (3 experts of each of the 4 family detectors), standardized on the natural training sequences. Method: t-SNE (scikit-learn). Perplexity: 50. Initialization: PCA. Seed: fixed. Supplementary Figure 1: same method on 159 input features (per-sequence summaries of the structure and likelihood experts) after projection onto 30 principal components.

**Deposited designs.** Source: PDB. Keyword: DE NOVO PROTEIN. Release: 2022 or later. Method: X-ray, 3.5 Å or better. Filter: 30%-identity cluster contains no design released earlier. Chains: 66. Controls: 225 natural chains, 2.5 to 3.5 Å, same period. Input: sequence only. Neither set entered training or threshold setting. Earlier versions of the detector scored on this set: 3 (52 to 54 of 66 flagged).

**PDB-only natural sequences.** Procedure: ALIBI with natural training (1,625) and threshold-setting (2,673) sequences from the PDB only. Test: the natural test sequences of all three sources (Supplementary Table 1).

**Intervals.** Proportions: 95% Wilson.

## Acknowledgments

We thank Isha Harris and other employees of Fourth Eon Biosecurity, and unnamed individuals, for discussion, feedback and help with responsible disclosure. We thank Yash Bhargava for comments on the manuscript.

## Supplementary figures and tables

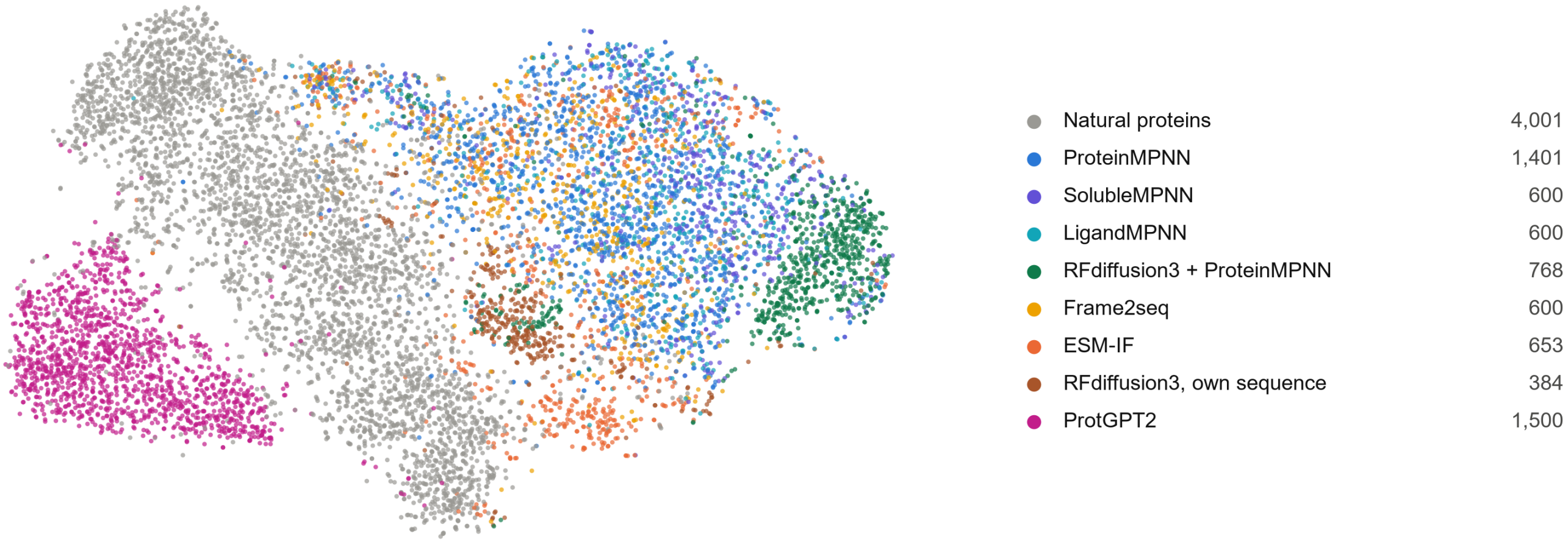

**Supplementary Figure 1. Input features before passing through ALIBI.** t-SNE of the 159 input features of the structure and likelihood experts (standardized on natural sequences, 30 principal components, perplexity 50).

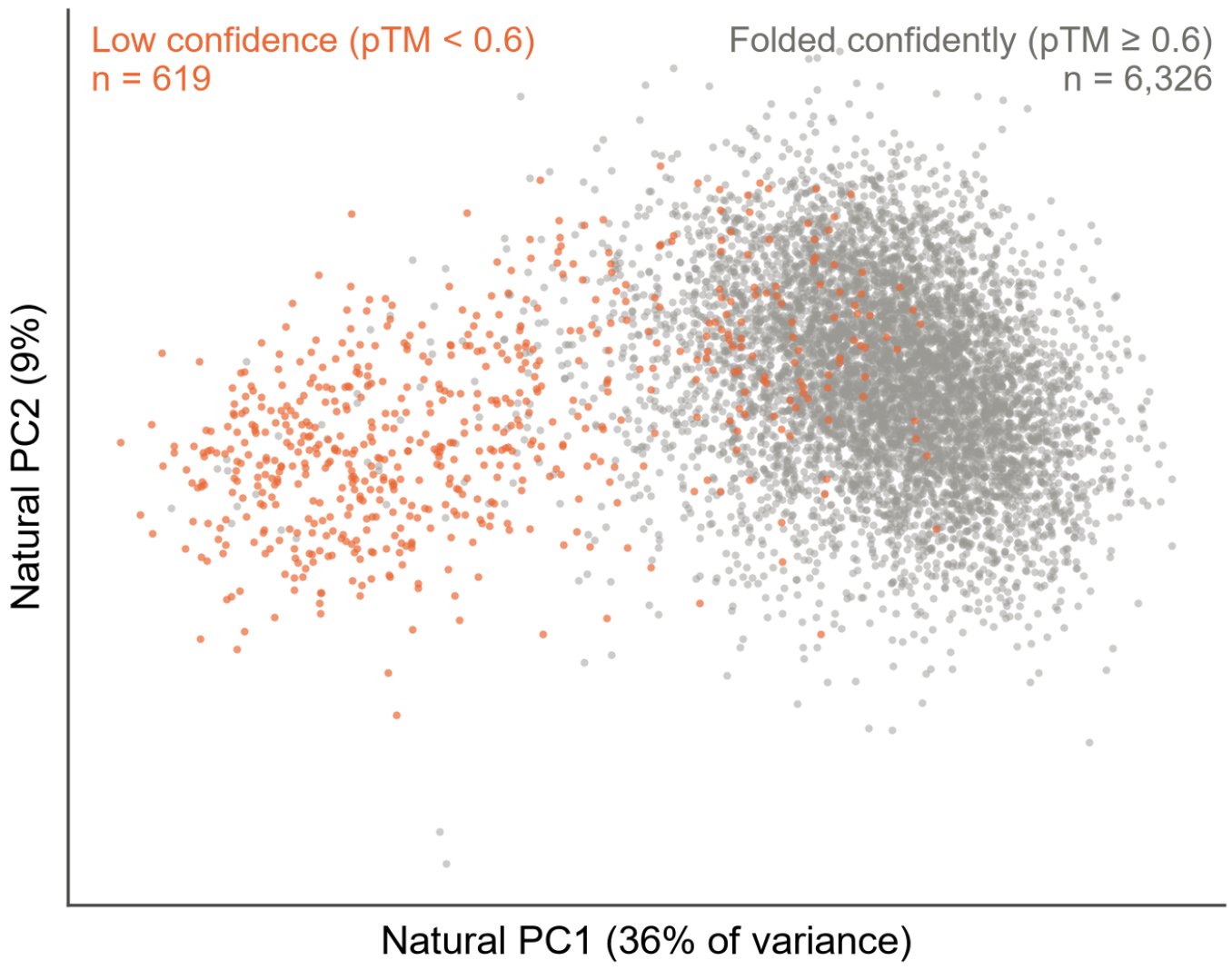

**Supplementary Figure 2. Structure within the natural set.** Natural sequences alone, in principal components fitted on natural sequences. Orange: 619 of 6,945 natural sequences that ESMFold folds with pTM below 0.6.

**Supplementary Table 1. ALIBI trained and thresholded with PDB chains as its only natural sequences.** Natural test sequences flagged at its 1% thresholds, by any family detector and by each.

| Natural test sequences | n | Any detector | ProteinMPNN | ESM-IF | ProtGPT2 | EvoDiff |
| --- | --- | --- | --- | --- | --- | --- |
| PDB chains | 2,647 | 1.1% | 0.3% | 0.2% | 0.3% | 0.4% |
| UniRef50 | 19,904 | 41.2% | 11.6% | 2.1% | 2.9% | 38.5% |
| Swiss-Prot | 8,242 | 5.5% | 1.2% | 0.4% | 1.8% | 3.3% |

---